\newif\iffinalmode
\newif\ifdraftmarkup
\newif\ifstubbudget
\edef\buildjob{\jobname}
\edef\finaljob{\detokenize{paper-final}}
\ifx\buildjob\finaljob \finalmodetrue \fi
\iffinalmode\else \draftmarkuptrue \fi

\finalmodetrue

\newcommand{\celeritas}{}

\ifdefined\celeritas
  \newcommand{\sys}[0]{Celeritas}
  \newcommand{\sysFirst}[0]{Cl}
\else
\fi

\newcommand{\sysColor}[0]{SysGreen}

\documentclass[sigconf,nonacm]{acmart}
 \iffinalmode\else
  \makeatletter\@ACM@reviewfalse\makeatother
\fi

\title{\sys{}: Architecture-Aware FHE Kernel Generation Across Diverse GPUs}

\usepackage{array}  %
\usepackage{multirow}  %

\usepackage{xcolor}
\usepackage{xspace}
\usepackage[normalem]{ulem}       %
\usepackage{soul}                  %
\usepackage{tikz}
\usepackage{mathtools}             %
\usepackage{subcaption}
\usepackage{cleveref}

\usepackage[inline]{enumitem}   %

\iffinalmode
  \usepackage[disable]{todonotes}  %
\else
  \usepackage[textwidth=19em,textsize=small]{todonotes}
  \usepackage{etoolbox}
  \makeatletter
  \patchcmd{\@todonotes@drawMarginNote}{\node(Y)[below=of X]{};}{}{}%
    {\PackageWarning{my_tex_helpers}{todonotes spacer patch failed}}
  \makeatother
\fi

\newcommand{\mytilde}{\raise.17ex\hbox{$\scriptstyle\mathtt{\sim}$}}

\DeclareMathSymbol{\minus}{\mathord}{operators}{"2D}

\newcommand{\fig}[1]{Figure~\ref{#1}\xspace}

\newcommand{\tab}[1]{Table~\ref{#1}\xspace}
\newcommand{\sect}[1]{Section~\ref{#1}\xspace}

\newcommand{\eq}[1]{Equation~\ref{#1}\xspace}

\newcommand{\algo}[1]{Algorithm~\ref{#1}\xspace}
\newcommand{\chap}[1]{Chapter~\ref{#1}\xspace}

\makeatletter
\DeclareRobustCommand\onedot{\futurelet\@let@token\@onedot}
\def\@onedot{\ifx\@let@token.\else.\null\fi\xspace}
\makeatother

\newcommand*\mycirc[1]{%
  \begin{tikzpicture}[baseline=(C.base)]
    \node[fill=black,text=white,draw,circle,inner sep=0.5pt](C) {#1};
  \end{tikzpicture}}

\iffinalmode
  \DeclareRobustCommand{\result}[1]{\mbox{\strut#1}}
  \DeclareRobustCommand{\derived}[1]{\mbox{\strut#1}}
  
  \DeclareRobustCommand{\peachresult}[1]{%
    \PackageWarning{my_tex_helpers}{Peach-node result `#1'}\mbox{\strut#1}}

\else
  \DeclareRobustCommand{\result}[1]{{\fboxsep=0pt\colorbox{yellow!55}{\strut#1}}}
  \DeclareRobustCommand{\derived}[1]{{\fboxsep=0pt\colorbox{cyan!22}{\strut#1}}}
  
  \DeclareRobustCommand{\peachresult}[1]{{\fboxsep=0pt\colorbox[HTML]{FFCBA4}{\strut#1}}}

\fi

\makeatletter
\newcommand{\noteanchor}{%
  \@bsphack\tikz[remember picture]\coordinate;\@esphack\marginpar{}}
\makeatother

\iffinalmode
  \newcommand{\outline}[1]{\leavevmode\noteanchor}
  \newcommand{\summary}[1]{\leavevmode\noteanchor}
  \newcommand{\pargoal}[1]{\leavevmode\noteanchor}
\else
  \newcommand{\outline}[1]{\leavevmode
    \todo[color=blue!20, nolist, size=\scriptsize, author={Outline}]{#1}}
  \newcommand{\summary}[1]{\leavevmode
    \todo[color=blue!40, nolist, size=\scriptsize, author={Purpose}]{#1}}
  \newcommand{\pargoal}[1]{\leavevmode
    \todo[color=teal!30, nolist, size=\scriptsize, author={\P{} Goal}]{#1}}
\fi

\iffinalmode
  \newcommand{\mnew}[1]{#1}

  \newcommand{\mdel}[1]{}
  \newcommand{\scratch}[1]{}
\else\ifdraftmarkup
  \newcommand{\mnew}[1]{\textcolor{blue}{#1}}

  \newcommand{\mdel}[1]{\textcolor{red}{\sout{#1}}}
  \newcommand{\scratch}[1]{}
\else
  \newcommand{\mnew}[1]{#1}

  \newcommand{\mdel}[1]{}
  \newcommand{\scratch}[1]{}
\fi\fi

\iffinalmode
  \newcommand{\reviewflag}[1]{\noteanchor}
  \newcommand{\canshorten}[1]{\noteanchor}
  \newcommand{\smell}[1]{\noteanchor}
  \newcommand{\aisuggest}[1]{\noteanchor}
\else
  \newcommand{\reviewflag}[1]{%
    \todo[color=red!40, size=\scriptsize, author={Flag}]{#1}}
  \newcommand{\canshorten}[1]{%
    \todo[color=violet!30, size=\scriptsize, author={Shorten}]{#1}}
  \newcommand{\smell}[1]{%
    \todo[color=orange!40, size=\scriptsize, author={Smell}]{#1}}
  \newcommand{\aisuggest}[1]{%
    \todo[color=green!30, size=\scriptsize, author={AI}]{#1}}
\fi

\colorlet{authormike}{teal!75!black}
\colorlet{authorsid}{magenta!75!black}
\colorlet{authordimitrios}{brown!85!black}
\colorlet{authorchristos}{olive!85!black}

\iffinalmode
  
  \newcommand{\authornotein}[3]{\noteanchor}
\else\ifdraftmarkup
  
  \newcommand{\authornotein}[3]{%
    \todo[color=#1!20, bordercolor=#1, size=\scriptsize, author={#2}]{#3}}
\else
  
  \newcommand{\authornotein}[3]{%
    \todo[color=#1!20, bordercolor=#1, size=\scriptsize, author={#2}]{#3}}
\fi\fi

\newcommand{\tmike}[1]{\authornotein{authormike}{Mike}{#1}}

\iffinalmode
  \colorlet{placeholderframe}{black!35}
  \colorlet{placeholderfill}{black!4}
\else
  \colorlet{placeholderframe}{orange!70!black}
  \colorlet{placeholderfill}{orange!6}
\fi

\newcolumntype{L}[1]{>{\raggedright\let\newline\\\arraybackslash\hspace{0pt}}m{#1}}
\newcolumntype{C}[1]{>{\centering\let\newline\\\arraybackslash\hspace{0pt}}m{#1}}
\newcolumntype{R}[1]{>{\raggedleft\let\newline\\\arraybackslash\hspace{0pt}}m{#1}}
\newcolumntype{M}[1]{>{\raggedright\arraybackslash}m{#1}}

\soulregister\cite7
\soulregister\ref7
\soulregister\pageref7
\soulregister\fig7
\soulregister\tab7
\soulregister\sect7
\soulregister\eq7
\soulregister\algo7
\soulregister\chap7
\soulregister\mycirc7
\soulregister\xspace7

\newcount\stubcount
\newcommand{\stubline}[1]{%
  {\color{black!12}\rule[-0.15\baselineskip]{#1}{0.6\baselineskip}}}
\newcommand{\stub}[1]{%
  \leavevmode
  \stubcount=#1\relax
  \ifstubbudget\else\ifnum\stubcount>3 \stubcount=3\relax\fi\fi
  \ifnum\stubcount>1
    \stubline{\dimexpr\linewidth-\parindent\relax}\newline
    \advance\stubcount by -1
  \fi
  \loop\ifnum\stubcount>1
    \stubline{\linewidth}\newline
    \advance\stubcount by -1
  \repeat
  \stubline{0.55\linewidth}}

\iffinalmode
  
\else
  
\fi

\iffinalmode
  \newcommand{\optional}[1]{\noteanchor}
\else
  \newcommand{\optional}[1]{%
    \todo[color=black!8, size=\scriptsize, author={Optional}]{#1}}
\fi

\usetikzlibrary{shapes.callouts}
\colorlet{stampadded}{green!50!black}
\colorlet{stampmodified}{orange!85!black}
\makeatletter
\newcounter{changestamp}
\newdimen\@stampdx
\def\@stampmonthday#1-#2-#3\@nil{#2-#3}
\tikzset{
  change stamp/.style={rectangle callout, draw=#1, fill=#1!15,
    line width=0.4pt, rounded corners=1pt, text=black, inner sep=1.2pt,
    text width=22pt, align=center, font=\sffamily\fontsize{5}{5.6}\selectfont}}
\newcommand{\@stamppicture}[3]{%
  \begin{tikzpicture}[remember picture, overlay]
    \coordinate (stamp-\@stampid) at (0,0);
    \iffinalmode\else
      \pgfextractx{\@stampdx}{\pgfpointanchor{current page}{center}}%
      \ifdim\@stampdx>\z@
        \node[change stamp=#1, anchor=west, xshift=2pt,
              callout relative pointer={(17pt,0pt)}]
          at (current page.west |- stamp-\@stampid)
          {#2\\\@stampmonthday#3\@nil};
      \else
        \node[change stamp=#1, anchor=east, xshift=-2pt,
              callout relative pointer={(-17pt,0pt)}]
          at (current page.east |- stamp-\@stampid)
          {#2\\\@stampmonthday#3\@nil};
      \fi
    \fi
  \end{tikzpicture}}
\newcommand{\@changestamp}[3]{%
  \stepcounter{changestamp}\edef\@stampid{\thechangestamp}%
  \def\@stampbox{\hbox{\@stamppicture{#1}{#2}{#3}}}%
  \ifvmode
    \edef\@stampprevdepth{\the\prevdepth}%
    \nointerlineskip\vbox to\z@{\@stampbox\vss}%
    \prevdepth=\@stampprevdepth\relax
  \else
    \@stampbox
  \fi}
\newcommand{\@stalenote}[1]{%
  \if\relax\detokenize{#1}\relax\else
    \ifvmode
      \PackageWarning{my_tex_helpers}{Stale note not shown (vertical mode or a
        float): put \string\staleflag{...} at the start of the paragraph that
        cites it}%
    \else
      \staleflag{#1}%
    \fi
  \fi}
\iffinalmode
  \newcommand{\staleflag}[1]{\noteanchor}
\else
  \newcommand{\staleflag}[1]{%
    \todo[color=red!55, size=\scriptsize, author={Stale data}]{\textbf{#1}}}
\fi
\DeclareRobustCommand{\addedon}[2][]{\@changestamp{stampadded}{Added}{#2}\@stalenote{#1}}
\DeclareRobustCommand{\modifiedon}[2][]{\@changestamp{stampmodified}{Modified}{#2}\@stalenote{#1}}
\makeatother

\setitemize{noitemsep,topsep=6pt,parsep=6pt,partopsep=0pt}

\newcommand{\tightertables}{\renewcommand{\arraystretch}{0.95}\setlength{\aboverulesep}{1.2pt}\setlength{\belowrulesep}{2pt}}
\AtBeginEnvironment{table}{\tightertables}
\AtBeginEnvironment{table*}{\tightertables}

\usepackage[dvipsnames]{xcolor}
\usepackage{listings}

\definecolor{codeblue}{RGB}{35,75,115}
\definecolor{codegray}{RGB}{95,100,105}
\definecolor{codeframe}{RGB}{205,212,220}
\definecolor{codebackground}{RGB}{247,249,251}
\definecolor{codegreen}{RGB}{30,110,65}

\lstdefinestyle{lucis}{
  language=C,
  basicstyle=\fontsize{7}{8.5}\selectfont\ttfamily,
  commentstyle=\color{codegray},
  keywordstyle=\color{codegreen}\bfseries,
  morekeywords={bits,f2i,round,__viaddmnmx_u32},
  alsoletter={_},
  backgroundcolor=\color{codebackground},
  rulecolor=\color{codeframe},
  frame=single,
  frameround=tttt,
  xleftmargin=5pt,
  xrightmargin=5pt,
  columns=fullflexible,
  keepspaces=true,
  showstringspaces=false,
  breaklines=true,
  breakatwhitespace=true,
  aboveskip=0pt,
  belowskip=0pt
}

\hypersetup{
    colorlinks=true,
    linkcolor=blue,      %
    urlcolor=cyan        %
}

\definecolor{SysGreen}{HTML}{1B7A3E} 
\graphicspath{{figures_celeritas/}}

\author{Siddharth Jayashankar}
\email{sidjay@cmu.edu}
\affiliation{%
  \institution{Carnegie Mellon University}
  \city{Pittsburgh}
  \state{Pennsylvania}
  \country{USA}
}

\author{Michael B. Sullivan}
\email{misullivan@nvidia.com}
\affiliation{%
  \institution{NVIDIA}
  \city{Austin}
  \state{Texas}
  \country{USA}
}

\author{Simon Langowski}
\email{slangows@mit.edu}
\affiliation{%
  \institution{Massachusetts Institute of Technology}
  \city{Cambridge}
  \state{Massachusetts}
  \country{USA}
}

\author{Wenting Zheng}
\email{wenting@cmu.edu}
\affiliation{%
  \institution{Carnegie Mellon University}
  \city{Pittsburgh}
  \state{Pennsylvania}
  \country{USA}
}

\author{Dimitrios Skarlatos}
\email{dskarlat@cs.cmu.edu}
\affiliation{%
  \institution{Carnegie Mellon University}
  \city{Pittsburgh}
  \state{Pennsylvania}
  \country{USA}
}

\author{Christos Kozyrakis}
\email{ckozyrakis@nvidia.com}
\affiliation{%
  \institution{NVIDIA}
  \city{Santa Clara}
  \state{California}
  \country{USA}
}

\begin{document}

\begin{abstract}

GPUs have emerged as the preferred platform for FHE acceleration.
However, modern GPU architectures differ in memory bandwidth, arithmetic throughput, and native instruction support.
Consequently, optimizations tuned for one GPU are often suboptimal, or even counterproductive, on another.
This problem is compounded by aggressive kernel fusion, which produces diverse call shapes that favor different execution strategies.
To address these challenges, we present \sys, a code-generation framework that specializes CKKS kernels to the target GPU and fused kernel shape.
Guided by an architectural analysis of FHE bottlenecks, \sys{} adapts algorithms and implementations to each GPU's limiting resource, tailoring traffic- or instruction-reducing optimizations to the target GPU's hardware balance.
Additionally, \sys{} leverages Tensor Cores in various formats, and implements kernel variants that specialize work mapping and tiling strategies to kernel dimensions.
On the NVIDIA B300 GPU, \sys{} runs CKKS bootstrapping in \result{6.6\,ms}\modifiedon{2026-11-11}, \derived{2.0$\times$}\modifiedon{2026-11-07} faster than Cerium, and in \result{3.8\,ms}\modifiedon{2026-11-12} with multi-GPU scaling.
Applications run \derived{1.8--2.2$\times$}\modifiedon{2026-11-11} faster: on eight B300s, ResNet-50 classifies an encrypted ImageNet image in \result{0.89\,s}\modifiedon{2026-11-11}, encrypted BERT-Base runs in \result{4.5\,s}\modifiedon{2026-11-11}, and Llama3-8B prefill runs in \result{22\,s}\modifiedon{2026-11-11}.
\sys{} on a next-generation VR200 GPU bootstraps in 4.4 ms, and four VR200s roughly match the speed of eight B300s.

\end{abstract}

\maketitle

\section{Introduction}

Fully Homomorphic Encryption \cite{gentry2009fully} (FHE) enables computation on encrypted data, providing cryptographic confidentiality without requiring trusted execution hardware
or non-collusion assumptions.
Encrypted AI inference is a promising application of FHE, where users submit encrypted queries to closed-weight, cloud-hosted models. 
This capability is valuable in privacy-sensitive domains such as healthcare and finance, but FHE's computational overhead remains a major barrier to adoption, making acceleration essential.

Custom FHE ASICs~\cite{CraterLake, ARK, Sharp, Cinnamon} address FHE's computational overheads, but their design and manufacturing costs limit deployment.
These constraints have motivated GPU-based FHE acceleration~\cite{100x,Phantom_FHE,TensorFHE,WarpDrive,Neo,FIDESlib,cheddar,easyFHE,theodosian,cerium}\tmike{I just started us off, this list is not final.}, 
which exploits the massive data parallelism and high memory bandwidth of commercially available GPU hardware.
Recent works~\cite{cheddar, theodosian} have advanced GPU FHE performance, with Cerium~\cite{cerium} even demonstrating speeds competitive with FHE ASICs.
These advances have established GPUs as the de facto platform for FHE acceleration.

Pushing GPU FHE performance further  requires addressing the diversity of modern GPUs, which differ significantly in memory bandwidth, integer throughput, cache capacity, and Tensor Core capabilities.
These differences expose different bottlenecks for the same FHE program.
For example, in Cerium's CKKS bootstrap, \result{96\%} of execution time on the NVIDIA RTX PRO 6000 is memory-bound, whereas \result{73\%} of execution time is compute-bound on the NVIDIA B300.
This contrast reflects the more than $7\times$ higher integer-to-memory throughput ratio on the RTX PRO 6000 than on the B300.
Consequently, generic implementations risk leaving significant performance untapped across architectures.

Tensor Cores further complicate this architectural balance.
Their throughput, supported numerical formats, and instruction interfaces vary across GPU generations. For example, INT8
throughput per unit of DRAM bandwidth is approximately $15\times$ lower on B300 than on A100, while FP16 throughput per unit of bandwidth nearly doubles.
Thus, a format effective on one GPU may
become unfavorable on another. Furthermore,
exploiting Tensor Cores requires
emulating modular arithmetic, introducing decomposition and reconstruction overheads that can offset the throughput advantage. 
The appropriate execution units and arithmetic
mapping therefore need to be specialized to  the target architecture.

Fortunately, CKKS-FHE offers a wide design space for addressing these architectural bottlenecks, and GPU programmability enables creating specialized implementations to exploit this space. 
Alternative arithmetic algorithms, data representations, execution units, and work mappings trade instruction demand against memory traffic and resource usage.
Constants can be precomputed or reconstructed during execution, modular reductions can be performed eagerly or deferred, and matrix-structured computations can target vector or Tensor Cores.
These choices allow kernel implementations to be tailored
to the resource balance of each architecture and unlock substantial performance gains.

Extensive kernel fusion and compiler support further expand this design space. 
Fusion groups many limbs into one kernel, potentially allowing per-thread overheads such as address calculations to be shared.
Meanwhile, compile-time knowledge of value ranges and call shapes enables specialized arithmetic and kernel organization.
Since fusion also changes parallelism and on-chip resource demands, exploiting these opportunities requires considering both the target architecture and the fused computation.

Navigating this large design space, however, requires detailed architectural analysis and profiling to identify bottlenecks, understand
the tradeoffs between alternatives, and motivate implementations that address the limiting resources.
In this paper, we present \sys{}, an architecture-aware backend for FHE kernel generation built around this approach. We profile and characterize FHE execution across diverse GPUs and use the resulting insights to develop specialized implementations and new arithmetic constructions.

Our analysis reveals that non-modular work, particularly address generation, competes with modular arithmetic for integer execution resources, creating pipeline stalls
that limit bandwidth utilization.
Our insight is that shared access patterns allow \sys{} to amortize it, relieving integer-pipeline pressure and enabling kernels to exploit more bandwidth.
Similarly, compile-time value bounds enable range-tracked arithmetic to select cheaper modular reduction implementations, further reducing integer instructions.

On bandwidth-bound GPUs, however, additional instructions can be worthwhile if they save bytes. Here, our insight is that twiddles can be recovered from their Shoup quotients, retaining Shoup's faster multiplication while
halving twiddle-table storage. Although reconstruction can outweigh these benefits in isolation, extensive kernel fusion exposes reuse that amortizes its cost
across multiple products. Our Compressed Shoup construction exploits this reuse to reduce memory traffic while limiting additional instruction demand.

For base conversion, we find that vector-core emulation work limits gains from higher Tensor Core throughput. 
Our FP16 construction focuses on minimizing vector-core overheads and on architecture-aware specialization of various kernel shapes.

\sys{} coordinates these choices through architecture- and shape-specific kernel variants, matching instruction demand, memory traffic, and arithmetic mapping to each GPU's resource balance to deliver end-to-end gains. We evaluate \sys{} across HBM and non-HBM GPUs.
On one B300 GPU, \sys{} reduces CKKS bootstrapping
latency from \result{13.1~ms} to \result{6.55~ms}, a \derived{2.0$\times$}\modifiedon{2026-11-11} speedup
over Cerium.
It accelerates HELR, ResNet-20, ResNet-50, and BERT-Base by
\derived{1.8--2.2$\times$}, and encrypted BERT-Base executes in \result{13.8~s}\modifiedon{2026-11-11}.
Applying the techniques to Cheddar yields a \derived{1.56$\times$}\modifiedon{2026-11-11}
speedup on the B300, demonstrating their applicability
beyond Cerium. 
We will release \sys{} as an open-source extension to
Cerium~\cite{cerium}. 
Overall, \sys{} makes the following contributions:
\begin{itemize}[leftmargin=10pt,topsep=2pt,parsep=1pt]
    \item Architectural characterization of CKKS execution across diverse GPUs, identifying
    how hardware balance, native arithmetic capabilities,
    and fused kernel structure affect performance bottlenecks
    and implementation choices.

    \item An architecture-aware backend that specializes
    FHE kernels to the target GPU and workload.
    \item Specialized range-tracked modular arithmetic and Compressed Shoup multiplication, which address hardware balance.
    \item An FP16 Tensor Core construction for base
    conversion that minimizes emulation overheads, with variants
    specialized to accumulation length and instruction interface.
    \item Evaluation across GPUs demonstrating
    \derived{1.3--2.1$\times$} speedups over Cerium. 
    \sys{} executes CKKS bootstrapping in
    \result{6.55~ms} on one B300, \result{3.79~ms}
    with multi-GPU scaling, and \result{4.4~ms} on the VR200. Applications run 1.8--2.2$\times$ faster than Cerium.
\end{itemize}

\begin{figure*}[tb]
    \vspace*{-0em}%
    \centering
    {%
    \captionof{table}{Peak memory and compute throughputs of NVIDIA datacenter GPUs.}
    \label{tab:gpu-int32-comparison}
    \vspace{-0.75em}%
    \Small
    \tightertables%
    \setlength{\tabcolsep}{5pt}
    \newcommand*{\gpuname}[1]{{\Small\shortstack{#1}}}%
    \begin{tabular}{lccccc@{\hspace{16pt}}cc}
        \toprule
        & \multicolumn{5}{c}{HBM GPUs} & \multicolumn{2}{c}{Non-HBM GPUs} \\
        \cmidrule(lr){2-6}\cmidrule(lr){7-8}
        & \gpuname{A100\\80GB SXM~\cite{nv_a100_ds}}
        & \gpuname{H200\\SXM~\cite{nv_h200_page}}
        & \gpuname{B200\\SXM~\cite{nv_hgx_b200_pcf}}
        & \gpuname{B300\\SXM~\cite{nv_bwu_ds}}
        & \gpuname{VR200\\\cite{nv_vr_nvl72_page}}
        & \gpuname{L40S\\\cite{nv_l40s_ds}}
        & \gpuname{RTX PRO\\6000 S.E.~\cite{nv_rtxpro6000se_ds}} \\
        \midrule
         Year
            & 2020 & 2023 & 2024 & 2025 & 2026 & 2023 & 2025 \\
        Architecture
            & Ampere & Hopper & Blackwell & Blackwell Ultra & Rubin & Ada & Blackwell \\
        Memory Technology
            & HBM2e & HBM3e & HBM3e & HBM3e & HBM4 & GDDR6 & GDDR7 \\
        Peak DRAM Bandwidth (TB/s)
            & 2.0 & 4.8 & 7.8 & 7.7 & 19.2 & 0.9 & 1.6 \\
        Peak IMAD.LO$^{*}$ (TOPS)
            & 19.5 & 33.5 & 37.5 & 37.5 & 65.0 & 45.8 & 60.0 \\
        IMAD.LO / DRAM BW (op/byte)
            & 9.6 & 7.0 & 4.8 & 4.9 & \textcolor[HTML]{C62828}{\textbf{3.4}} & \textcolor[HTML]{1B7F3B}{\textbf{53.0}} & 37.6 \\
    \bottomrule
    \addlinespace[1.5pt]%
        \multicolumn{8}{@{}l}{\scriptsize$^{*}$Integer Multiply-Add (32b\,$\times$\,32b\,+\,32b, low 32 bits), counted as two operations~\cite{nv_cuda_bpg_13_4}.}
    \end{tabular}
    }
    \vspace{\dimexpr 10pt-0.5em\relax}%

  \modifiedon{2026-11-07}%
\includegraphics{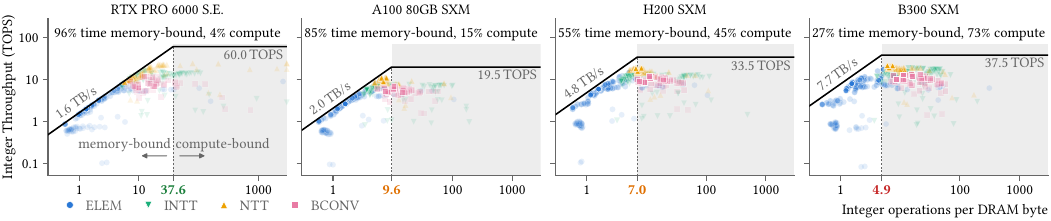}\par
  \vspace{-1.25em}%
  \caption{Rooflines of Cerium's~\cite{cerium} bootstrap benchmark.
  Each point is one kernel with opacity proportional to its runtime.}
  \label{fig:rooflines}
\end{figure*}

\section{Background}
\label{sec:background}

CKKS~\cite{ckks} is an FHE scheme for encrypted computation over real or complex values, making it a popular choice for encrypted AI applications. CKKS ciphertexts can be represented as tensors of modular integers, exposing data parallelism that makes the scheme well suited to GPU acceleration. We provide background on CKKS operations and the GPU primitives that implement them.

\subsection{CKKS, RNS, and Modular Arithmetic}

\hspace{10pt}\textbf{CKKS Ciphertexts.}
CKKS~\cite{ckks} packs a vector of real or complex values into a single ciphertext, with each entry occupying a \emph{slot}. A ciphertext consists of two polynomials, each with $N$ coefficients.

\textbf{Multiplication, Rotation, and Evaluation Keys.}
CKKS programs combine slotwise additions and multiplications with cyclic rotations of the packed vector. The key-switching operations associated with ciphertext multiplication and rotation use auxiliary data called
\emph{evaluation keys}. These keys can be large, making their repeated accesses an important source of GPU memory traffic.

\textbf{Bootstrapping.}
Each ciphertext supports a limited number of successive multiplications before it must be refreshed.
Bootstrapping restores this multiplicative budget, allowing computation to continue. 
However, it requires many NTTs, base conversions, and modular arithmetic operations, making it expensive. Its high cost makes bootstrapping an important target for accelerating FHE workloads and consequently central to our evaluation.

\textbf{RNS and Limbs.}
Ciphertext polynomial coefficients are large  integers modulo a ciphertext modulus $Q$, making direct arithmetic expensive.
Implementations therefore choose $Q$ as a product of word-sized primes $q_i$ and use the residue number system (RNS) to perform arithmetic independently modulo each prime.
Each prime produces a \emph{limb} containing the  residues of all $N$ coefficients.
Consequently, CKKS kernels operate on dense arrays of word-sized values, exposing parallelism across both limbs and coefficients.
This combination of dense computation and extensive data parallelism makes RNS-based CKKS well suited to GPU acceleration.

\textbf{Barrett and Montgomery Reduction.}
To avoid expensive integer division when reducing results modulo $q_i$, implementations use Barrett or Montgomery reduction. 
Barrett reduction estimates the quotient using a precomputed reciprocal, then corrects the remainder.
Montgomery arithmetic instead uses a scaled representation that simplifies reduction.
Both implement modular reduction through integer multiplications, shifts, and additions.

\textbf{Shoup Multiplication.}
When one operand is known in advance, Shoup multiplication~\cite{shoup2021arithmetic} uses a precomputed quotient to reduce the instructions required for modular multiplication.
However, storing both the operand and its quotient doubles the table storage, trading additional memory traffic for fewer arithmetic instructions.

\textbf{NTT.}
The number-theoretic transform (NTT) is the modular
counterpart of the FFT and transforms polynomial
multiplication into pointwise multiplication; the inverse
NTT (INTT) reverses this transformation. A radix-2 NTT processes the coefficients through $\log_2 N$ butterfly stages using precomputed constants called \emph{twiddles}. Successive stages access different coefficient pairs, requiring indexing and data movement in addition to modular arithmetic.

\textbf{Base Conversion.}
Base conversion changes a polynomial's RNS representation
from one set of primes to another. Its main computation
is a modular matrix multiplication between input residues
and precomputed conversion factors. This matrix structure
makes base conversion a candidate for Tensor Core
acceleration.

\subsection{GPU Execution and Tensor Cores}

\hspace{10pt}\textbf{Kernel Fusion.}
Isolated FHE operations often produce short-running GPU kernels that underutilize the hardware.
Kernel fusion addresses this inefficiency by combining multiple operations into one kernel, reducing launches and intermediate memory traffic. 
\emph{Horizontal fusion} groups independent work, such as operations across limbs or ciphertext polynomials, while \emph{vertical fusion} combines dependent operations so intermediate values can remain on-chip.
These benefits make fusion a key component of GPU FHE acceleration. At the same time, fusion changes the parallelism, reuse, and resource requirements that the backend must account for.

\textbf{Tensor Cores.}
Tensor Cores run fixed-shape matrix multiply-accumulate (MMA) operations through several interfaces.
Warp-level \texttt{mma.sync} executes synchronously with
register-held operands and accumulators, while Hopper's
\texttt{wgmma} enables asynchronous execution to overlap
with independent work.
Blackwell and Rubin's \texttt{tcgen05} further reduces register and issue pressure by allowing one thread to issue MMAs that accumulate in \emph{tensor memory}. However, results must then be transferred into registers for vector-core processing. FP16 output tiles have also
grown from $16{\times}8$ for \texttt{mma.sync} to
$64{\times}256$ for \texttt{wgmma} and $128{\times}256$
for single-CTA \texttt{tcgen05}. Larger tiles offer higher arithmetic throughput but incur
greater instruction-issue overhead, requiring sufficient
work to amortize this cost.
For FHE, the cost of exploiting this higher throughput
also includes coordinating with vector cores, which
prepare operands and reconstruct and reduce the Tensor
Core results to implement modular arithmetic. The best
interface therefore depends on whether its arithmetic
advantage outweighs these synchronization and data
movement costs for the given call shape.

\textbf{FP16 Format.}
FP16 stores 10 fraction bits, 5 exponent bits, and 1 sign bit. For normalized values, an implicit leading one provides 11 bits of significand precision.
A nonzero integer's magnitude is represented in the form
$(1.f)_2\times2^e$, where the exponent specifies the position of the leading bit. 
For example, $1365$ is represented exactly as $(1.0101010101)_2\times2^{10}$: the leading one is implicit, and the remaining 10 bits, \texttt{0101010101}, form the stored fraction.
FP16 therefore represents every 11-bit unsigned integer exactly, with the sign bit extending it to negative values of the same magnitude.
\section{Motivation}
\label{sec:motivation}

Specialization can exploit the vast implementation space of FHE to unlock substantial end-to-end performance gains.
However, architectural differences across GPUs mean that a technique that relieves a bottleneck on one GPU can increase pressure on the limiting resource of another.
Navigating this space therefore requires architectural analysis to understand which costs dominate execution and where specialization pays off.
The following subsections examine how hardware balance, Tensor Core capabilities, and kernel fusion create these tradeoffs and opportunities.

\subsection{Hardware Balance Changes Optimization Priorities and Effectiveness}
\label{sec:motivation:hardware-balance}

The balance between integer throughput and memory bandwidth varies widely across modern GPUs, as \Cref{tab:gpu-int32-comparison} illustrates.
For example, the GDDR7-based RTX PRO 6000 provides \derived{7.7$\times$}\modifiedon{2026-11-13} higher integer throughput per unit memory bandwidth than the HBM-based B300. This difference in hardware balance means that the same FHE program can encounter different bottlenecks across these architectures.

\Cref{fig:rooflines} illustrates this effect through roofline diagrams for Cerium's bootstrapping benchmark.
On the RTX PRO 6000, kernels to the left of the ridge point account for 96\% of total kernel execution time, indicating that memory bottlenecks dominate execution.
In contrast, for the same workload on the B300, kernels to the right of the ridge point account for 73\%\modifiedon{2026-11-13} of total kernel execution time, indicating predominantly compute-bound execution.
Thus, optimizing the same workload requires prioritizing memory traffic on one architecture and instruction demand on the other.

This difference also exposes an opportunity beyond the memory-centric optimizations emphasized by prior work~\cite{cerium,cheddar,theodosian}.
Memory-intensive elementwise kernels achieve nearly
90\% DRAM bandwidth utilization on the RTX PRO 6000, but only about 40\% on the B300, leaving much of its available bandwidth untapped. Specialization that reduces integer work can potentially improve performance by enabling kernels to consume more of the available bandwidth.

FHE's implementation space provides ways to handle these differences through specialization.
For example, reconstructing constants during execution reduces memory traffic at the cost of additional integer instructions, benefiting bandwidth-bound kernels. Precomputing and loading them makes the opposite tradeoff, potentially benefiting instruction-bound kernels. Similarly, reusing integer calculations reduces addressing instructions but increases the per-thread working set.
An opportunity exists to reduce demand on the limiting resource by accepting additional costs on resources with available capacity.
An effective backend must select these tradeoffs according to the target architecture and kernel bottlenecks.

\subsection{Tensor Cores Affect Arithmetic Mapping}
\label{sec:motivation:arithmetic}

\begin{figure}[ht]
  \centering
  \includegraphics[width=\linewidth]{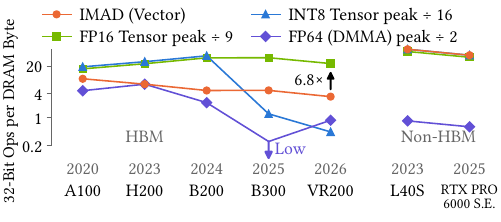}
  \vspace{-2em}
  \caption{Peak 32-bit integer throughput
  normalized by DRAM bandwidth across GPU generations.
  Specifications are from NVIDIA data
  sheets~\cite{nv_a100_ds,nv_h200_page,nv_hgx_b200_pcf,
  nv_bwu_ds,nv_vr_nvl72_page,nv_l40s_ds,
  nv_rtxpro6000se_ds,nv_rtxpro_wp,nv_cuda_bpg_13_4}.
  Tensor Core rates account for the digit products required
  by each mapping: 2 for FP64, 9 for FP16, and 16 for INT8.}
  \label{fig:gpu-trends}
  \vspace{-0em}%
\end{figure}

Tensor Cores introduce another dimension to hardware balance as their arithmetic throughput relative to vector cores varies widely across GPUs and numerical formats.
\Cref{fig:gpu-trends} illustrates these differences through idealized 32-bit multiplication throughput, normalized by DRAM bandwidth. On non-HBM GPUs, IMAD provides
\derived{38--53} operations per DRAM byte, and idealized INT8 and FP16 Tensor Core rates are no higher. On HBM GPUs, however, Tensor Cores can offer a substantial throughput advantage, creating an opportunity to relieve vector-core bottlenecks.

This advantage also changes across generations.
Idealized INT8 throughput relative to IMAD rises from \derived{$2.0\times$} on A100 to \derived{$7.5\times$} on B200. Between B200 and B300, however, bandwidth-normalized INT8 throughput falls by \derived{$29.1\times$}, reaching just \derived{$0.26\times$} IMAD, and drops further on VR200. Meanwhile, FP16 reaches \derived{$6.7$--$6.8\times$} IMAD on B300 and VR200, and exceeds idealized FP64 throughput by at least \mnew{\derived{$3.2\times$}}\modifiedon{2026-11-13}.
Consequently, prior FP64-based approaches~\cite{Neo,HyperDrive} risk underutilizing the arithmetic throughput available
on newer GPUs.
If AI workloads continue to drive GPU designs towards low-precision floating-point arithmetic,
FP16's throughput advantage over the INT8 and FP64 paths on newer GPUs is likely to persist.

However, these idealized rates account only for digit products. They exclude the surrounding work required to emulate modular arithmetic: operand decomposition, data conversion, result reconstruction, and modular reduction. 
This work executes on vector cores, consuming the same resources that offloading seeks to relieve.
Tensor Core implementations must therefore offer enough additional throughput to compensate for these costs.

Exploiting this throughput gap requires architecture-aware specialization. The backend must jointly choose digit widths, accumulation lengths, and instruction paths that preserve exactness while limiting vector-core work. Where Tensor Core throughput is ample, additional digit products can be worthwhile if they eliminate vector-core conversions or reconstruction work. Where the throughput advantage is small, retaining vector-core arithmetic may be faster. The appropriate mapping
therefore depends on both the target architecture
and kernel structure.

\subsection{Fusion Creates New  Possibilities}
\label{sec:motivation:fusion}

Kernel fusion is an important technique in GPU acceleration of FHE. However,
fusion changes the context in which
implementations execute. 
Because fusion opportunities vary across program regions, the backend receives calls with different shapes, dependency structures, and resource
requirements.

Fusion can expose independent work with shared access patterns and shared factors. These create new opportunities for amortizing costs. This reuse can make an implementation worthwhile even when its overheads would outweigh its benefits in isolation.
Similarly, fusion exposes intermediate value ranges, enabling cheaper or deferred modular reductions.
These opportunities also depend on call shape. For example, larger calls can amortize Tensor Core preparation and reconstruction costs, while smaller calls may favor vector-core implementations or lower-overhead interfaces.
Consequently, targeting the GPU alone is insufficient. The backend must also specialize to each fused call's shape and structure.

\vspace{2mm}
\textbf{Opportunity for End-to-End Acceleration.}
Our architectural analysis reveals complementary opportunities across FHE kernel families.
Hardware balance determines when to reduce memory traffic or instruction demand, Tensor Core capabilities create opportunities for alternative arithmetic mappings, and fusion exposes reuse that can amortize their overheads.
FHE's diverse implementation space provides the flexibility to exploit these opportunities, but doing so requires specialization to both the target GPU and each fused call's shape and structure.
The following sections show how \sys{} translates these insights into specialized implementations and coordinates them across kernel families to achieve substantial end-to-end gains.
\section{\sys{} Design Overview}
\label{sec:design}
\sys{} is an architecture-aware backend built into Cerium~\cite{cerium}. It receives the Cerium compiler's fused limb intermediate representation (IR) and generates CUDA kernels specialized to the target architecture. The IR exposes the fused operations, their input and output shapes, RNS basis identifiers, and compile-time constants. \sys{} uses this information to identify
shared access patterns, propagate value bounds, and exploit reuse within fused operations.

To characterize the target architecture, \sys{} uses profiling and tuning microbenchmarks that measure integer instruction throughput, memory bandwidth,
conversion costs, and the performance of Tensor Core formats and interfaces. Combined with workload profiling, these measurements inform heuristics that select kernel variants according to architectural bottlenecks and properties.
The following sections describe how \sys{} resolves architectural bottlenecks through specialization.
\section{Adapting Kernels to Hardware Balance}
\label{sec:balance}

FHE kernels admit multiple implementations that trade
compute instructions against memory traffic. Whether this
tradeoff pays off depends on the GPU's hardware
balance. Consequently, \sys{} generally favors
\emph{compute-centric} implementations on HBM GPUs,
reducing instructions even at the cost of additional
memory traffic, and \emph{memory-centric} implementations
on non-HBM GPUs, spending additional instructions
to reduce traffic.

\subsection{Compute-Centric: Fewer Instructions}
\label{sec:balance-compute}

To first order, the execution time of a compute-bound kernel scales with the instruction demand on its busiest execution pipeline.
Modular arithmetic places heavy demand on the integer (INT) pipeline.
Address and index calculations consume the same resources, adding overhead to modular multiplication and reduction.
Our compute-centric optimizations therefore target both addressing and arithmetic instructions to relieve integer-pipeline pressure.

\begin{figure}[t]
  \centering
\includegraphics{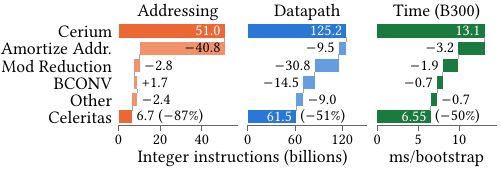}
\vspace{-1.5em}
  \caption{Integer instruction counts and bootstrap time
  on the B300 as optimizations are successively applied.
  }
  \label{fig:instruction-attribution}
  \vspace{-0.8em}%
\end{figure}

\fig{fig:instruction-attribution} presents the integer instructions for
bootstrapping on a B300 GPU as we apply the compute-centric optimizations
covered in this section, along with the bootstrap time required when successively
applying the optimizations. FHE programs are statically determined, so we can count and classify each kernel's instructions statically. Cerium's backend executes \result{51.0} billion
\emph{addressing} instructions\footnote{We classify an integer instruction 
as \emph{addressing} if its result is used only to form a memory address or 
to route data through a warp shuffle.}
and \result{125.2} billion \emph{datapath}
instructions to perform modular arithmetic. \sys{} removes
\derived{87\%} of the addressing and \derived{51\%} of the datapath
instructions. Address amortization and optimized modular reduction, described here, account
for more than three quarters of that saving, and base conversion
(\sect{sec:tc}) accounts for about half of the rest. \sys{} reduces the cost of modular reduction in three ways: \begin{enumerate*}[label=(\arabic*), itemjoin={{; }}, itemjoin*={{; and }}]
\item \emph{range tracking} enables fewer reductions
\item \emph{specialized arithmetic} makes each one cheaper
\item a \emph{one-instruction correction} finishes them.
\end{enumerate*}

\textbf{Address Amortization.}
Through SASS instruction analysis, we identify addressing as accounting for nearly \derived{30\%} of the integer instructions executed by Cerium's~\cite{cerium} bootstrapping benchmark.
This exposes a substantial opportunity to free integer execution resources for modular arithmetic.
The overhead is particularly pronounced in NTT and INTT kernels, where butterfly and transpose access patterns require multiple indexing instructions per thread.
Cerium's NTT assigns four coefficients to each thread, requiring warp-shuffle exchanges every two butterfly stages and index calculations to route
coefficients between threads.

Our insight is that horizontally fused limbs share
access patterns, allowing the same index calculations to serve multiple limbs.
\sys{} exploits this reuse by batching work within each thread, rather than assigning the same coefficient of each limb to separate threads.
This amortizes address generation over more arithmetic work.
Furthermore, rows that share a prime use identical twiddle factors. Mapping these rows to the same threads allows a single twiddle-address calculation to serve multiple rows.
Together, these choices reduce both the frequency of exchanges and the addressing work per computation.
Although the larger per-thread working set increases memory pressure, the instruction savings outweigh it for compute-bound kernels.

\textbf{Range-Tracked Reduction.} Reducing every residue to the canonical range $[0, q)$ after each operation requires many integer instructions. Letting a residue grow instead, provided it fits the input of the next operation, removes conditional corrections and lets the remaining reductions use cheaper arithmetic. With a 28-bit prime, values up to $16q$ fit a 32-bit word, and a sum of up to $32$ products of canonical residues stays below $2^{61}$.\footnote{This is the widest input \sys{} handles with one Barrett reduction~\cite{barrett1986implementing}: beyond it, the quotient estimate or the uncorrected remainder no longer fits in a 32-bit word.} 

Keeping track of bounds by hand is error-prone, so
\sys{} brings automatic bound propagation to the FHE backend and uses the bounds to generate code rather than only to check it~\cite{vroom}. 
Bounds are calculated in the logical way: two numbers in the range $[0, q)$ sum to the range $[0, 2q)$, and their product lies in $[0, q^2)$.
Conditional corrections are omitted until bounds indicate that the operation would overflow the datatype. Furthermore, \sys{} does not use a fixed reduction technique. Instead, it exploits the spread in modular-reduction rates across input and output ranges.

\begin{figure}[t]
  \vspace{-0em} %
  \centering
  \modifiedon{2026-11-06}%
    \centering
    \includegraphics{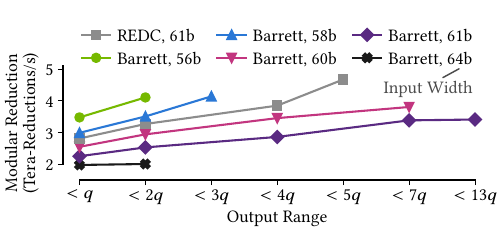}
  \vspace{-2em}
  \caption{Throughput of range-optimized modular
  reduction routines on a B300. Performance grows with smaller input widths or more output redundancy.}
  \label{fig:modmul}
  \label{fig:modred}
  \vspace{-1em}%
\end{figure}

\textbf{Specializing Modular Reduction.}
\fig{fig:modred} shows the improvements of using range-aware Barrett reduction on a B300. 
Each line is a routine specialized to one input width, and the x-axis shows the range its output is allowed to occupy. Throughput rises as the input narrows and as the allowed output widens. 
\sys{} finds that nearly all Barrett inputs in the element-wise kernels fit in 56--58 bits, where reduction is up to \derived{1.76$\times$} faster than the general routine.

\fig{fig:modred} shows that Montgomery reduction (REDC)~\cite{montgomery1985modular} is \result{1.25$\times$} faster than Barrett reduction on the same 61-bit input, but it returns the result $T\,2^{-32} \bmod q$ instead of $T \bmod q$. 
However, for multiplication by a constant known at compile time, preprocessed keys, and plaintexts, \sys{} replaces $c$ with a new constant $c' = c\,2^{32} \bmod q$. 
Multiplying by $c'$ with Montgomery's algorithm then multiplies by $c$ in standard form---ciphertexts remain unchanged.

\textbf{One-Instruction Conditional Correction.}
A conditional correction maps a value from a redundant range such as $x\in[0,2q)$ into $[0,q)$ by subtracting $q$ when $x\ge q$. Although range tracking eliminates corrections wherever the bounds permit, some remain necessary. To minimize their cost, \sys{} exploits unsigned arithmetic: when $x<q$, the subtraction $x-q$ wraps to a value larger than $x$; otherwise, it produces $x-q<x$. The correction can therefore be expressed as $\min(x,\,x-q)$, which can be evaluated in one instruction using the CUDA intrinsic \texttt{\_\_viaddmin\_u32(x, -q, x)}. 

Over the bootstrap, \sys{}'s specialized modular arithmetic eliminates \result{30.8} billion datapath instructions, the largest datapath reduction in \fig{fig:instruction-attribution}. Along with address amortization, this plays a major role in reducing the bootstrap's instruction bottlenecks.

\subsection{Memory-Centric: Fewer Bytes}\label{sec:balance-memory}
\begin{figure}[t]
  \centering
  \modifiedon{2026-11-10}%
  \includegraphics{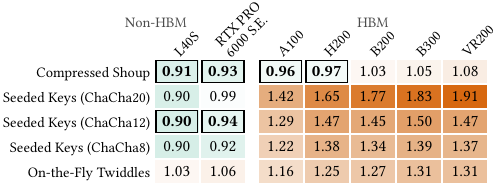}
  \vspace{-2em}%
  \caption{Relative bootstrap time with each memory-centric technique  enabled against the same GPU's default configuration without it. Boxes mark what \sys{} enables by default on each GPU.}
  \label{fig:memory-heatmap}
  \vspace{-1.5em}%
\end{figure}

On the other hand, 
memory-centric techniques reduce DRAM traffic, but often
require additional integer instructions. Since the benefit of this tradeoff depends on hardware balance, \sys{}
enables each technique only on GPUs where memory traffic
limits performance.
\fig{fig:memory-heatmap} evaluates \mnew{three} such techniques.

\begin{figure}[ht]
  \centering
  \modifiedon{2026-11-06}    
    \vspace{-0.5em}
\includegraphics{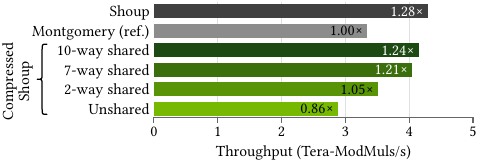}
  \vspace{-1em}
  \caption{Throughput of modular multiplication on a B300. Compressed Shoup approaches Shoup multiplication's raw throughput, with the same twiddle storage as Montgomery.}
  \label{fig:modmul:shoup}
  \vspace{-0.5em}%
\end{figure}

\textbf{Compressed Shoup.}
When one operand is known at compile time, Shoup
multiplication~\cite{shoup2021arithmetic} reduces the number
of multiplies required for modular arithmetic. However,
it stores both the constant and an additional precomputed quotient,
doubling the table storage. We introduce \emph{Compressed
Shoup}, which stores only the quotient to halve the memory traffic of Shoup multiplication.

Our first insight is that the quotient uniquely determines
a nonzero twiddle. For $0<w<q<2^{32}$ and odd $q$, Shoup
stores $w$ and $w'=\lfloor w\,2^{32}/q\rfloor$, but
$w=\lfloor w'q/2^{32}\rfloor+1$, because
$w'q/2^{32}$ lies strictly between $w-1$ and $w$.
\sys{} therefore stores only $w'$ and reconstructs $w$
using one high-half multiply (\texttt{IMAD.HI}) and one
add, thus halving twiddle-table storage.

Reconstructing the twiddle for every product, however, sacrifices Shoup's efficiency:
Compressed Shoup achieves only \derived{67\%} of Shoup's
throughput and \derived{86\%} of Montgomery's throughput (\fig{fig:modmul:shoup}). Our second insight is that this reconstruction cost need not be paid per product. Instead, reusing the reconstructed twiddle
across products amortizes the reconstruction overhead while retaining the memory benefits.
With just two products per reconstruction, Compressed Shoup already outperforms Montgomery multiplication, and with \result{ten}\modifiedon{2026-11-14} it nearly matches Shoup.

NTTs provide substantial opportunity for amortization. An $N$-point NTT has $\log_2 N$ layers,
with layer $\ell$ applying $2^{\ell-1}$ twiddles to $N/2$
butterflies. Thus, in a $2^{16}$-point NTT, each twiddle
serves $32{,}768$ products in the first layer but only one
in the last. \sys{} exploits this reuse by sharing
reconstructed twiddles across a thread's vector lanes
and, in early layers, across all threads in a block.

Kernel fusion creates further opportunities to amortize twiddle reconstruction. Since reuse within an NTT shrinks in later layers, \sys{} exploits additional sharing across horizontally fused limbs. Corresponding limbs of polynomials with the same RNS base use identical twiddles, so \sys{} maps their  coefficients to one thread and shares each reconstructed twiddle across them. This extends amortization to the late layers and raises the average sharing in \sys{}'s compressed
transforms to \derived{9.5} products per twiddle reconstruction.

Consequently, \sys{} halves twiddle-table storage and
reduces memory traffic while limiting added instructions. On GPUs where NTT execution is
memory-bound, this combination allows Compressed Shoup to retain much of Shoup's arithmetic advantage over Montgomery without Shoup's higher memory traffic.

\textbf{Seeded Keys.} One of the two polynomials in each evaluation key is uniformly random. \emph{Seeded keys} regenerate it on the GPU from a seed with the ChaCha cipher (256-bit key)~\cite{chacha}, at 20~\cite{rfc8439}, 12~\cite{adiantum}, or 8~\cite{too_much_crypto} rounds, instead of reading it from DRAM. On non-HBM GPUs, \sys{} defaults to 12 rounds, as in Adiantum~\cite{adiantum}.

\looseness=-1 \textbf{On-the-Fly Twiddles.} Prior work~\cite{cheddar} introduced this method. It is the extreme of this tradeoff: it stores no twiddle table. Each twiddle is computed as the modular product of two entries from a 512-word table per prime, and its Shoup quotient is then rebuilt. This removes nearly all twiddle traffic but adds several integer multiplies per twiddle, and it slows the bootstrap on every GPU we measure. Compressed Shoup, with its halving of Shoup memory traffic and only one amortized multiply per twiddle, offers a better tradeoff.

\textbf{GPU Specialization. } Every technique that helps a non-HBM GPU hurts the heavily compute-bound B200, B300, and VR200. With ChaCha12 seeded keys, the bootstrap runs \derived{6--10\%} faster on the non-HBM GPUs and \derived{1.3--1.5$\times$} slower on the HBM GPUs, where the cipher's integer instructions cost more than the saved traffic is worth. Compressed Shoup makes the bootstrap \derived{7--9\%} faster on the L40S and RTX PRO 6000, \derived{3--4\%} faster on the A100 and H200, and \derived{3--7\%} slower on the most compute-bound HBM GPUs. \sys{} tailors kernels to each GPU, enabling a memory-centric optimization only where DRAM bandwidth is scarce. The A100 and H200 thus keep Compressed Shoup, non-HBM GPUs employ all memory-centric optimizations, and the three newest HBM GPUs use none of them. 
\section{Base Conversion on Tensor Cores}\label{sec:tc}
\setlength{\abovedisplayskip}{4pt plus 1pt minus 2pt}\setlength{\belowdisplayskip}{4pt plus 1pt minus 2pt}\setlength{\abovedisplayshortskip}{2pt plus 1pt minus 1pt}\setlength{\belowdisplayshortskip}{3pt plus 1pt minus 1pt}%

Base conversion performs modular matrix multiplication, making it a natural candidate for Tensor Core acceleration. On HBM GPUs, Tensor Cores offer substantially higher arithmetic throughput than vector cores (\Cref{fig:gpu-trends}), but their native operations do not directly implement exact 32-bit modular arithmetic.
Exploiting this throughput therefore requires a construction that preserves exactness while controlling emulation overheads. In this section, we propose an FP16 construction for base conversion and explain the tradeoffs underlying its design.
Using FP16 is both attractive and challenging---it stays fast on recent GPUs with limited INT8 Tensor Core support, but it requires extra conversion instructions and careful management of its accumulators to stay exact.

\subsection{Emulating 32-bit Integer Dot Products Using FP16 Tensor Cores}
\label{sec:tc-dot}

FP16 Tensor Cores can emulate integer dot products by decomposing each operand into small integer \emph{digits}.
An FP16 multiply-accumulate operation multiplies two FP16 operands and adds their product to an FP32 accumulator.
FP16 exactly represents every integer of magnitude up to $2^{11}$, while FP32 does so up to $2^{24}$. Thus, individual digit products fit exactly in FP32, but accumulating several products requires additional headroom. Longer dot products therefore require narrower digits to stay exact.

For example, consider a dot product of $K=32$ terms with 27-bit integer operands. 
Decomposing each operand into three signed 10-bit digits requires nine digit products per multiplication. 
Each digit has magnitude at most $2^9$, so each product has magnitude at most $2^{18}$.
The sum of 32 products for each digit pairing therefore has magnitude at most $2^{23}$, within FP32's exact integer range.

However, digit-product count alone does not determine performance. Operand decomposition and result reconstruction require vector-core work, including conversions to FP16 and from FP32, which can offset the Tensor Cores'
throughput advantage. An effective implementation must therefore preserve exact accumulation while limiting
the vector-core work required to prepare operands and recover results. 
The following subsections explain how \sys{} exploits the structure of base conversion to achieve these goals.

\subsection{Emulating Base Conversion with FP16}
\label{sec:tc-fp16}

For each output modulus $q$, base conversion computes
\[
    y=\sum_{k=0}^{K-1}x_kF_k\bmod q,
\]
where $x_k$ are input RNS residues and $F_k$ are static
conversion factors. Cerium uses 28-bit RNS primes and
at most 32 input limbs, permitting exact FP16 emulation
with nine digit products per input (\Cref{sec:tc-dot}). However, \sys{} exploits the static
conversion factors to reduce the vector-core work
required for reconstruction.

\sys{} first centers each residue by subtracting $2^{27}$
and decomposes the resulting signed value into three
FP16 digits, giving
\[
    x_k=d_{k,0}+2^{10}d_{k,1}
        +2^{19}d_{k,2}+2^{27},
\]
where $|d_{k,0}|\le512$ and
$|d_{k,1}|,|d_{k,2}|\le256$.
Centering introduces a fixed offset whose contribution,
$2^{27}\sum_{k=0}^{K-1}F_k\bmod q$, depends only on the
static conversion factors and can therefore be precomputed.

The straightforward implementation in \Cref{sec:tc-dot}
accumulates the nine digit pairings separately, leaving
nine partial sums for the vector cores to reconstruct.
Our key insight is to fold the residue digits'
positional weights into the static conversion factors,
then decompose each weighted factor in a common radix
$R$. This allows products from different residue digits
to share an output weight and accumulate together,
reducing reconstruction work.
Specifically, for $w_0=1$, $w_1=2^{10}$, and $w_2=2^{19}$,
\sys{} precomputes
\[
    C_{k,i}=w_iF_k\bmod q
\]
and decomposes each weighted factor as
\[
    C_{k,i}=c_{k,i,0}+R\,c_{k,i,1}+R^2c_{k,i,2}.
\]

\begin{figure}[h]
  \centering
  \definecolor{planeA}{HTML}{7DB0EA}
\definecolor{planeB}{HTML}{2A78D6}
\definecolor{planeC}{HTML}{174A8C}
\begin{tikzpicture}[
    font=\small,
    cell/.style={draw=#1!80!black, fill=#1!18, line width=0.4pt,
      minimum width=34.5pt, minimum height=12pt, inner sep=0pt},
    acc/.style={draw=#1!80!black, fill=#1!10, line width=0.5pt, rounded corners=1.5pt,
      minimum width=34.5pt, minimum height=13pt, inner sep=0pt},
    flow/.style={-latex, line width=0.5pt, black!55},
    note/.style={align=left, inner sep=0pt, anchor=west, text width=86pt},
  ]
  \def\colstep{39.5pt}  %
  \def\rowstep{14.5pt}
  \foreach \j/\col in {0/planeA, 1/planeB, 2/planeC} {
    \node[font=\footnotesize, anchor=south] at ({\j*\colstep}, 5pt) {$R^{\j}$};
  }
  \node[font=\footnotesize, anchor=south, inner sep=0pt] at ({1*\colstep}, 18pt) {constant digits, radix $R$};
  \foreach \l/\w/\bits in {0/0/10, 1/10/9, 2/19/9} {
    \node[font=\footnotesize, anchor=east, inner sep=0pt] at ({-0.5*\colstep - 5pt}, {-\l*\rowstep})
      {$d_{\l}$\,{\color{black!60}(\bits\,b)}};
    \foreach \j/\col in {0/planeA, 1/planeB, 2/planeC}
      \node[cell=\col] (p\l\j) at ({\j*\colstep}, {-\l*\rowstep}) {\scriptsize $d_{\l}\,c_{\l,\j}$};
  }
  \node[note, anchor=north west] at ({2.5*\colstep + 4pt}, 13pt)
    {\textbf{9 FP16 products} $d_i c_{i,j}$ per multiply-add, each an exact integer, $|d_i c_{i,j}| < 2^{19}$};
  \foreach \j/\col in {0/planeA, 1/planeB, 2/planeC} {
    \node[acc=\col] (t\j) at ({\j*\colstep}, {-2*\rowstep - 22.5pt}) {$T_{\j}$};
    \draw[flow] (p2\j.south) -- (t\j.north);
  }
  \node[note] at ({2.5*\colstep + 4pt}, {-2*\rowstep - 22.5pt})
    {\textbf{3 FP32 sums}, each exact over all $K$ inputs};
  \node[draw=black!75, line width=0.5pt, rounded corners=1.5pt, inner xsep=4pt, inner ysep=2.5pt,
        anchor=north] (r) at ({1*\colstep}, {-2*\rowstep - 39pt})
    {$\big(T_0 + R\,T_1 + R^2\,T_2\big) \bmod q$};
  \foreach \j in {0,1,2} \draw[flow] (t\j.south) -- (t\j.south |- r.north);
  \node[note] at ({2.5*\colstep + 4pt}, {-2*\rowstep - 47pt})
    {\textbf{1 reduction} mod $q$ on the vector cores};
\end{tikzpicture}%
  \vspace{-0.6em}%
  \caption{Folding positional weights into the conversion
  factors allows nine FP16 digit products per input to
  feed three exact FP32 accumulators.}
  \label{fig:hmma}
  \vspace{-1em}%
\end{figure}
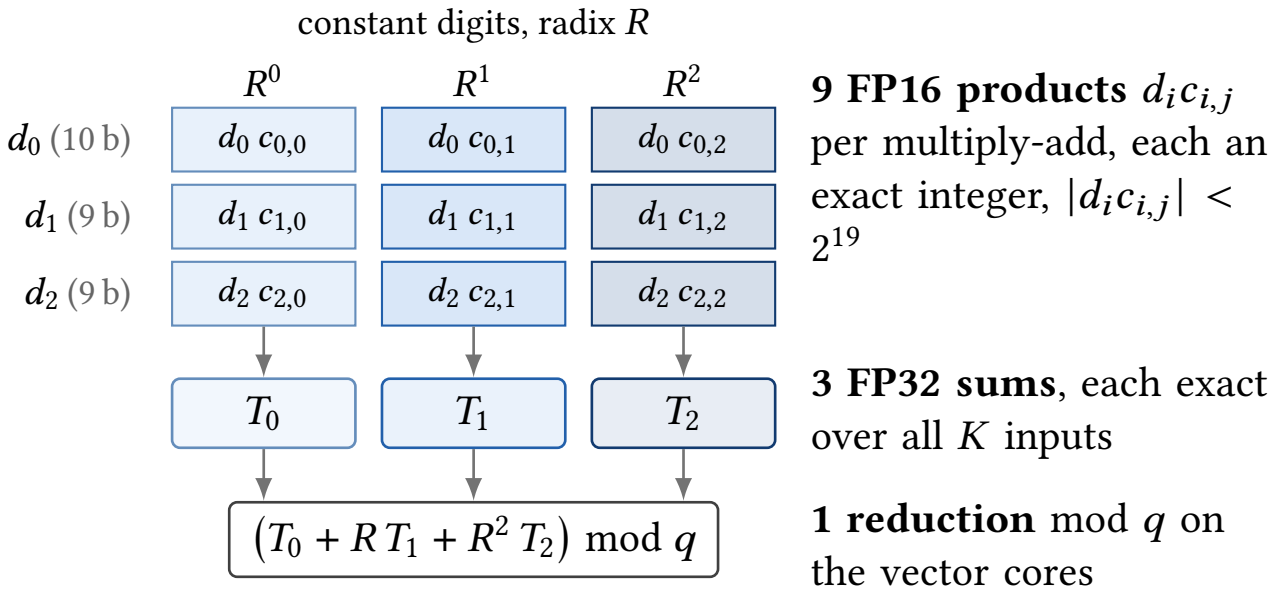

With this construction, each product's output weight
depends only on the constant-digit index $j$. Contributions
from all three residue digits can therefore share one
accumulator per power of $R$. As \fig{fig:hmma} illustrates,
the nine products per input form a grid whose columns
accumulate over all $K$ inputs into three FP32 sums,
\[
    T_j=s_j+
    \sum_{k=0}^{K-1}\sum_{i=0}^{2}
    d_{k,i}c_{k,i,j},
    \qquad j\in\{0,1,2\}.
\]
The precomputed seeds $s_j$ absorb the centering offset:
\[
    s_0+R\,s_1+R^2s_2
    \equiv2^{27}\sum_{k=0}^{K-1}F_k\pmod q.
\]
Integer arithmetic then reconstructs the output as
\[
    y\equiv T_0+R\,T_1+R^2T_2\pmod q,
\]
without carry propagation between the FP32 accumulators.

This reduces the number of partial sums reconstructed
on vector cores from nine to three, but triples the
products contributing to each accumulator. Each sum
now contains $3K$ products and its seed, so exactness
requires additional headroom. A sufficient condition, independent
of accumulation order, is
\[
    |s_j|+
    \sum_{k=0}^{K-1}\sum_{i=0}^{2}
    |d_{k,i}c_{k,i,j}|
    \le2^{24}.
\]
Since the residue digits satisfy
$|d_{k,0}|+|d_{k,1}|+|d_{k,2}|\le1024$,
defining $M_j=\max_{k,i}|c_{k,i,j}|$ gives
\[
    |s_j|+K\,1024\,M_j\le2^{24}.
\]

The radix $R$ must therefore yield constant
digits that are exactly representable in FP16 and
satisfy the accumulation bound, including the seeds.
Its choice also affects conversion overheads, as the
next subsection explains.

\subsection{Converting Between Integer and FP16}\label{sec:tc-i2f}

\begin{figure}[h]
    \centering
\includegraphics{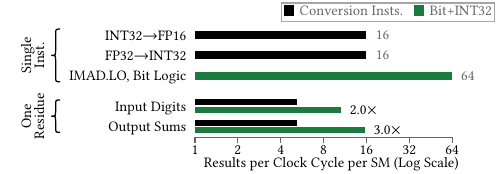}
    \vspace{-2em}
    \caption{FP16 conversion instructions run at a quarter of the integer rate; replacing them with bit manipulations speeds up each residue's conversion by 2--3$\times$.
    }
    \label{fig:conversion-tricks}
    \addedon{2026-11-16}%
  \vspace{-1em}%
  \end{figure}

FP16 emulation requires converting integer inputs to
floating point and accumulated sums back to integers,
but these conversions can introduce substantial overhead.
\fig{fig:conversion-tricks} shows that, on the B300,
integer-to-FP16 and FP32-to-integer conversions achieve
only one quarter of the throughput of integer
multiply-add and bitwise logic instructions. We observe
the same relative throughput across all GPUs in this
paper. To reduce this overhead, \sys{} replaces most
conversions with bit manipulations~\cite[Section~17--2]
{hackers_delight}~\cite{emmart_fp_modexp}.

These replacements exploit the FP16 encoding of
$[1024, 2048)$. With the sign and exponent fixed to
those of $1024.0$, inserting the integer bits of
$f<1024$ into the fraction field produces $1024+f$
exactly. \sys{} constructs this encoding by extracting
a field $f$ from the residue and OR-ing it into the
bits of FP16 $1024.0$, avoiding an explicit conversion.
For example, $f=300$ produces $1324.0$. Subtracting
$1536.0$ then removes the bias and centers the 10-bit
digit, yielding $300-512=-212.0$.
The OR is folded into field extraction, while a packed
FP16 subtraction processes two digits at once.
Together, these operations eliminate INT32$\rightarrow$FP16
conversions and make input-digit construction
\result{2.0$\times$} faster
(\fig{fig:conversion-tricks}).

For output sums, \sys{} applies the same principle to the FP32 interval $[2^{23},2^{24})$. 
It seeds accumulators to keep their values within this interval, where the fraction bits directly encode the integer offset from $2^{23}$. 
For example, adding 1000 to a seed of $2^{23}$ produces $8{,}389{,}608.0$, whose fraction field contains 1000. Reinterpreting the full encoding as an integer therefore recovers the sum plus a fixed bias, which \sys{} accounts for in its precomputed constants.
This avoids an explicit FP32$\rightarrow$INT32 conversion and makes reading a residue's three output sums \result{3.0$\times$} faster (\fig{fig:conversion-tricks}).

However, this technique requires keeping
the accumulator within $[2^{23},2^{24})$, where its
fraction bits directly encode an integer offset.
Since signed products can increase or decrease its
value, the seed must leave sufficient headroom in
both directions to keep every intermediate sum
within this interval.
As $K$ increases, additional products require more
headroom. \sys{} therefore adjusts the radix $R$,
which controls the constant-digit magnitudes and
the resulting accumulation bounds. This keeps all
three sums within the interval for $K\le12$, two
for $K\le20$, and one for $K\le31$, requiring zero,
one, or two explicit FP32$\rightarrow$INT32 conversions
per output, respectively. The remaining sums are
still exact but require conversion instructions
to recover their integer values.
\sect{sec:tc-nine} explains how narrower digits
provide additional headroom, trading more Tensor
Core products for fewer vector-core conversions.

\subsection{GPU and Shape Specialization}\label{sec:tc-special}

Architecture and kernel shape dictate the performance profile of each kernel. Thus, no single base-conversion kernel is globally the fastest. \sys{} therefore specializes base conversion in three ways: by the number of digit products, by GPU, and by call shape.

\textbf{Specializing Digit Products.}\label{sec:tc-nine}
The construction in \sect{sec:tc-fp16} requires nine FP16 products per input, but fewer products do not always mean lower execution time.
Even with the bit manipulations of \sect{sec:tc-i2f}, dot products longer than twelve inputs still require FP32$\rightarrow$INT32 conversions.
\sys{} therefore provides a second construction that splits each residue into four unsigned 7-bit digits, requiring twelve products per input.
Its narrower digits leave more accumulation headroom, so all three FP32 sums can be read from their bits for $K \le 16$.
Which construction is faster depends on $K$ and on the interface's tile size.
With \texttt{mma.sync}, each MMA instruction covers 16 products of the dot product, so the nine- and twelve-product constructions require $\lceil 3K/16 \rceil$ and $\lceil K/4 \rceil$ instructions per accumulator, respectively.
\sys{} uses nine products with \texttt{mma.sync} for $K\ge13$ and twelve products below, and its \texttt{tcgen05} kernels always use twelve.

\begin{figure}[ht]
    \centering
    \modifiedon{2026-11-11}%
      \vspace{-1em}%
\includegraphics{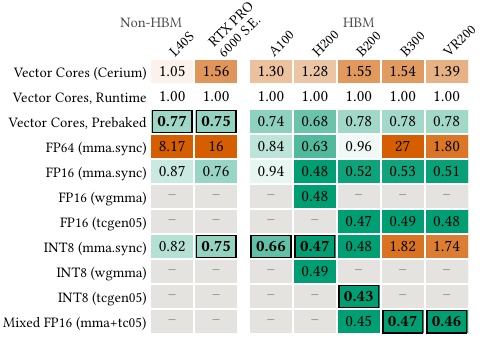}
  \vspace{-5mm}%
    \caption{BCONV time relative to \sys{}'s \textit{Runtime} kernel (lower is faster); the fastest format (boxed) varies by GPU.}
    \label{fig:tc-formats}
  \vspace{-2mm}%
  \end{figure}

  \textbf{Specializing by GPU.}\label{sec:tc-gpus}
\fig{fig:tc-formats} reports the aggregate execution time
of the bootstrap's BCONV calls across formats,
interfaces, and GPUs. Results are normalized to
\sys{}'s optimized vector-core kernel
(\textit{Runtime}), which is itself
\derived{1.28--1.55$\times$} faster than Cerium's on HBM GPUs. The \textit{Prebaked} variant compiles
conversion factors and moduli into immediate operands
rather than loading them from memory.

The best Tensor Core format, however, changes across generations.
INT8 leads by a wide margin on the A100 and narrowly
on the H200 and B200. On the B300 and VR200, its lower MMA throughput makes it
\derived{1.7--1.8$\times$} slower than the vector-core baseline, while FP64 is \derived{27$\times$} slower on the B300. FP16 provides more consistent performance, remaining within \derived{5\%} of the best format
on every HBM GPU from Hopper onward and leading on the B300 and VR200.
On non-HBM GPUs, no Tensor Core format outperforms
the \textit{Prebaked} vector-core kernel. Here, eliminating constant loads is more effective than moving arithmetic to Tensor Cores, because these GPUs are bandwidth-bound. 

Together, these
results match the instruction throughput trends from \Cref{fig:gpu-trends}. 
The relative throughput of Tensor Core formats changes across HBM generations, while their limited advantage over vector cores on non-HBM GPUs leaves little headroom to offset emulation overheads. \sys{} therefore selects the arithmetic mapping per GPU, using INT8 on the A100, H200, and B200 and FP16 on the remaining HBM GPUs, and \textit{Prebaked} vector-core kernels on non-HBM GPUs.

\begin{figure}[ht]
    \centering
    \includegraphics{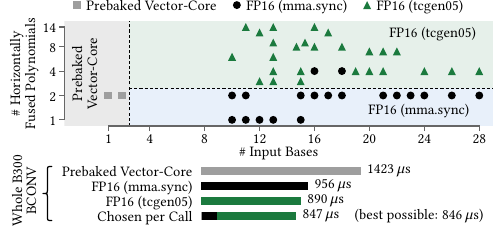}
    \caption{Markers show the fastest format for each BCONV in a B300 bootstrap; \sys{}'s choice is shaded. Choosing per call is \result{5\%} faster than the best single format (tcgen05).}
    \label{fig:bconv-routes}
    \addedon{2026-11-17}%
  \vspace{-1em}%
\end{figure}

\textbf{Specializing by Call Shape.}
On a single GPU, no kernel is fastest for every
call. \fig{fig:bconv-routes} maps the B300 bootstrap's
base-conversion calls by input count $K$ and number
of polynomials converted, marking the fastest of
three implementations for each call.
The results reveal three regions. Calls with one or
two inputs favor the prebaked vector-core kernel.
For larger input counts, calls converting one or two
polynomials favor FP16 \texttt{mma.sync}, while those
converting more polynomials favor FP16 \texttt{tcgen05}.

These regions reflect the work needed to amortize
each implementation's setup costs.  Prebaked
kernels avoid Tensor Core setup, while
\texttt{mma.sync} introduces operand preparation
and \texttt{tcgen05} adds tensor-memory management
and asynchronous synchronization. Consequently,
the higher-throughput interfaces become effective
as the amount of work per call increases.
\sys{} captures this behavior with two thresholds
on input count and polynomial count.
On the B300, this selection reduces aggregate BCONV
time by \result{5\%} relative to the best single
implementation and comes within \derived{1\%} of
the best measured per-call selection.
The bottom row of \fig{fig:tc-formats} shows similar
benefits on the B200 and VR200, where selecting
between the two FP16 interfaces per call reduces
time by \derived{4--5\%}.

\section{Evaluation}
\label{sec:evaluation}

We evaluate \sys{} against Cerium~\cite{cerium}, our primary baseline.
\sys{} replaces Cerium's backend while retaining its frontend, fusion, and cryptographic parameters, so both execute the same FHE programs. 
We follow its 128-bit security configuration: $N=2^{16}$, 28-bit RNS primes, $\log_2(PQ)<1782$, and $\log_2 Q<1446$, with main and ephemeral secret-key Hamming weights of $2^{15}$ and $2^{5}$.

\textbf{\sys{} on Cheddar: }To evaluate applicability beyond Cerium, we port \sys{}'s techniques to \emph{Cheddar}~\cite{cheddar}, a library with its own programs and parameters. The port, \emph{Ch.+\sysFirst{}}, changes only Cheddar's kernels. It amortizes the kernels' addressing, replaces conditional corrections with a single add-min instruction, restructures the NTT kernels, and moves base conversion to Tensor Cores. Cheddar's primes are up to 31 bits wide, so each centered residue is split into four signed 8-bit digits and each conversion factor into three signed digits, for twelve FP16 products; calls whose sums provably stay exact use three 10-bit digits and nine products instead. As in \sys{}, memory-centric techniques are enabled per GPU: Compressed Shoup is used only on non-HBM Blackwell GPUs.

We measure Cheddar's released code and Ch.+\sysFirst{} using the same programs and parameters.\footnote{Cheddar's artifact evaluation~\cite{cheddar_ae}
links against a prebuilt binary, and several application
routines, including sigmoid, ReLU, and convolution, are
absent from the open-source library~\cite{cheddar_lib}.
We reimplement these routines following the papers cited
by the artifact and obtain the ReLU polynomial coefficients
from the binary.}
Finally, we compare against \emph{Theodosian}~\cite{theodosian},
which adds memory-centric and base-conversion optimizations to Cheddar. Since its code has not been released, we use the execution times reported in the paper.

\subsection{Single-GPU Bootstrapping}

\begin{table}[h]
  \centering
  \caption{Single-GPU Bootstrap Time (ms)}%
  \vspace{-0.75em}
  \label{tab:bootstrap}%
  \addedon{2026-11-10}%
  {\Small
    \begin{tabular*}{\columnwidth}{@{\extracolsep{\fill}}lrrrrr@{}}
\toprule
GPU & \textcolor{\sysColor}{\sys} & Ch.+\sysFirst{} & Cerium & Ched. & Theo. \\
\midrule
RTX 4090 & \textbf{30.7} & 33.8 & 42.4 & 34.4 & -- \\
RTX 5090 & \textbf{14.8} & 18.0 & 21.9 & 19.4 & 15.2 \\
\midrule
L40S & \textbf{33.0} & 35.2 & 45.6 & 37.5 & -- \\
RTX PRO 6000 S.E. & \textbf{14.2} & 18.4 & 21.9 & 21.0 & -- \\
\midrule
A100 80GB SXM & \textbf{24.1} & 32.4 & 31.7 & 36.8 & 31.8 \\
H100 SXM & \textbf{13.2} & 18.6 & 18.9 & 23.2 & 17.8 \\
H200 SXM & \textbf{10.3} & 15.8 & 16.6 & 20.8 & 16.1 \\
B200 SXM & \textbf{7.01} & 11.7 & 13.5 & 18.3 & 14.0 \\
B300 SXM & \textbf{6.55} & 11.2 & 13.1 & 17.5 & -- \\
VR200 & \peachresult{\textbf{4.37}} & \peachresult{9.40} & \peachresult{9.38} & \peachresult{13.7} & -- \\
\bottomrule
\end{tabular*}
\par}
  \vspace{1pt}
  \parbox{\columnwidth}{\scriptsize
}
\end{table}

We use the same bootstrapping circuit as Cerium~\cite{cerium},
refreshing a fully packed ciphertext to 18 remaining
levels with approximately 20-bit precision while consuming
33 levels. The circuit uses CtS and StC decomposition
parameters of 4 and 3, respectively, a degree-31 Chebyshev
polynomial, and three double-angle iterations.

\tab{tab:bootstrap} reports bootstrapping latency across various GPUs.
\sys{} outperforms Cerium's backend by \derived{1.3--2.1$\times$}\modifiedon{2026-11-12}, with gains of \derived{1.4--1.5$\times$} on non-HBM GPUs and increasing gains across HBM generations, from \derived{1.3$\times$} on A100 to \peachresult{2.1$\times$} on VR200. These speedups highlight \sys{}'s adaptability across diverse GPU architectures. The benefits extend beyond Cerium: Ch.+\sysFirst{} outperforms Cheddar by \derived{1.4--1.6$\times$}\modifiedon{2026-11-12} on B200 and subsequent GPUs.

Compared with Theodosian's published results, the performance gap depends on hardware balance.
Its primarily memory-centric frontend optimizations make it competitive on the non-HBM RTX 5090, where its latency is within \derived{3\%} of \sys{}. However, \sys{} is \derived{1.3$\times$} faster on A100 and \derived{2$\times$} faster on B200. 
This widening gap is consistent with the growing importance of architecture-aware specialization to reduce compute as HBM bandwidth increases.

Overall, \sys{} completes bootstrapping in under \result{7\,ms} on B300 and under \peachresult{5\,ms} on VR200. To our knowledge, these are the fastest reported single-GPU times for CKKS bootstrap.

\subsection{Profiling Analysis}

\begin{figure}[ht]
  \centering
  \modifiedon{2026-11-10}%
\includegraphics{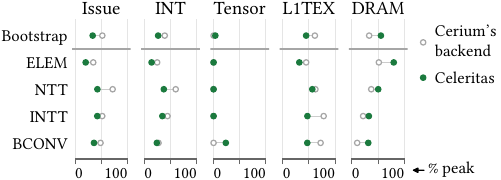}
    \vspace{-2em}
  \caption{Pipe and DRAM utilization of a B300 bootstrap.}
  \label{fig:pipe-utilization}
  \vspace{-0.5em}
\end{figure}

\begin{figure}[h]
  \centering
  \addedon{2026-11-14}%
\includegraphics{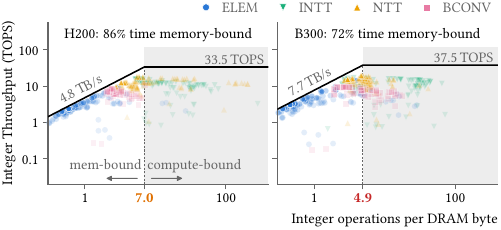}
  \vspace{-2em}
  \caption{Roofline of \sys{}'s bootstrap kernels on an H200 SXM GPU (left) and a B300 SXM GPU (right).}
  \label{fig:roofline-sys}
  \vspace{-0.5em}%
\end{figure}

\fig{fig:pipe-utilization} shows how \sys{}'s compute-centric
optimizations change resource utilization during a B300
bootstrap. \sys{} nearly halves kernel execution time
while reducing compute-pipeline utilization: issue
utilization falls from \result{52\%} to \result{33\%},
whereas DRAM utilization rises from \result{33\%} to
\result{55\%}. Thus, \sys{} moves nearly the same bytes
in half the time with about a third of the instructions,
allowing kernels to exploit more of the available
bandwidth. This change is reflected in the \sys{} rooflines shown 
in \fig{fig:roofline-sys}: memory-bound kernels now account
for \result{86\%}/\result{72\%} of bootstrap execution time 
on the H200/B300, compared with \result{55\%}/\result{27\%}
under Cerium's original backend
(\fig{fig:rooflines}), with most of these kernels
approaching the bandwidth roofline. 
Even with the B300's abundant DRAM bandwidth, every kernel family
achieves higher DRAM utilization; base conversion
increases from \result{10\%} to \result{31\%}.
Element-wise kernels, which account for over a third
of \sys{}'s execution time, now use \result{80\%}
of peak DRAM bandwidth, making further gains primarily
dependent on reducing memory traffic.

\begin{figure}[ht]
  \centering
  \modifiedon{2026-11-08}%
  \includegraphics{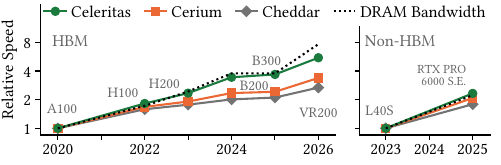}
  \vspace{-2.2em}
  \caption{Relative bootstrap and DRAM speeds across GPUs.}
  \label{fig:bootstrap-scaling}
  \vspace{-0.5em}%
\end{figure}

\fig{fig:bootstrap-scaling} plots bootstrap speed across
GPU generations, normalized to each framework's speed
on the A100, alongside the relative DRAM bandwidth trend.
An effective backend should exploit the GPUs' high
bandwidth, allowing FHE workloads to benefit from
bandwidth growth across generations. \sys{} closely
tracks this growth through the B300: from A100 to B300,
bandwidth increases by \derived{3.8$\times$} and
\sys{} speeds up by \derived{3.7$\times$}, remaining
within \derived{10\%} of the bandwidth trend on every
intervening GPU.
Bootstrapping runs \peachresult{1.5$\times$} faster on the next-generation VR200 than the current-generation B300, less than the growth of either its integer throughput (\derived{1.7$\times$}) or its bandwidth (\peachresult{>2$\times$}).
Neither resource is the limit, which points to a third: the memory access latency. VR200 could thus use further specialization of its own, for example green contexts and locality domains~\cite{nv_cuda_pg_green_contexts,nv_cuda_pg_locality_domains}, which place a kernel's compute next to the memory it accesses. We leave this to future work. On the non-HBM GPUs, where memory bandwidth is the main limit, bandwidth grows \derived{2.2$\times$}; \sys{} tracks that growth tightly.

\subsection{Application Execution}

\begin{table}[t]%
  \centering
  \caption{End-to-End Applications against the State of the Art}%
  \vspace{-0.75em}
  \label{tab:sota}%
  \addedon{2026-11-10}%
  {\Small\setlength{\tabcolsep}{4pt}%
\begin{tabular*}{\columnwidth}{@{\extracolsep{\fill}}llrrrr@{\hspace{5pt}}}
\toprule
\multirow{2}{*}{GPU} & \multirow{2}{*}{System} & HELR & ResNet-20 & ResNet-50 & BERT \\
 & & (ms/it) & (ms) & (s) & (s) \\
\midrule
\multirow{4}{*}{\begin{tabular}[c]{@{}l@{}}RTX PRO\\6000 S.E.\end{tabular}} & Cheddar & 25.2 & 717 & -- & -- \\
 & Ch.+\sysFirst{} & 20.5 & 611 & -- & -- \\
 & Cerium & 25.5 & 706 & 12.3 & 43.3 \\
 & \textcolor{\sysColor}{\sys} & \textbf{18.6} & \textbf{495} & \textbf{6.43} & \textbf{29.6} \\
\midrule
\multirow{5}{*}{A100 SXM} & Theodosian & 37.5 & 966 & 56.1\rlap{$^{\mathrm{N}}$} & -- \\
 & Cheddar & 49.0 & 1,260 & -- & -- \\
 & Ch.+\sysFirst{} & 43.7 & 1,110 & -- & -- \\
 & Cerium & 37.6 & 1,010 & 17.5 & 67.6 \\
 & \textcolor{\sysColor}{\sys} & \textbf{30.1} & \textbf{804} & \textbf{9.99} & \textbf{46.9} \\
\midrule
\multirow{5}{*}{H200 SXM} & Theodosian & 19.8 & 528 & -- & -- \\
 & Cheddar & 29.6 & 737 & -- & -- \\
 & Ch.+\sysFirst{} & 22.0 & 556 & -- & -- \\
 & Cerium & 20.0 & 544 & 8.72 & 33.2 \\
 & \textcolor{\sysColor}{\sys} & \textbf{13.1} & \textbf{353} & \textbf{4.50} & \textbf{21.2} \\
\midrule
\multirow{5}{*}{B200 SXM} & Theodosian & 18.0 & 472 & -- & -- \\
 & Cheddar & 27.7 & 665 & -- & -- \\
 & Ch.+\sysFirst{} & 17.1 & 436 & -- & -- \\
 & Cerium & 16.5 & 442 & 6.51 & 26.0 \\
 & \textcolor{\sysColor}{\sys} & \textbf{8.98} & \textbf{240} & \textbf{3.04} & \textbf{14.8} \\
\midrule
\multirow{4}{*}{B300 SXM} & Cheddar & 26.2 & 628 & -- & -- \\
 & Ch.+\sysFirst{} & 16.0 & 410 & -- & -- \\
 & Cerium & 15.9 & 428 & 6.24 & 25.1 \\
 & \textcolor{\sysColor}{\sys} & \textbf{8.70} & \textbf{233} & \textbf{2.89} & \textbf{13.8} \\
\midrule
\multirow{4}{*}{VR200} & Cheddar & \peachresult{20.2} & \peachresult{506} & -- & -- \\
 & Ch.+\sysFirst{} & \peachresult{14.3} & \peachresult{360} & -- & -- \\
 & Cerium & \peachresult{11.7} & \peachresult{308} & \peachresult{4.12} & \peachresult{17.4} \\
 & \textcolor{\sysColor}{\sys} & \peachresult{\textbf{6.02}} & \peachresult{\textbf{161}} & \peachresult{\textbf{1.99}} & \peachresult{\textbf{9.13}} \\
\bottomrule
\end{tabular*}
\par}
  \vspace{1pt}
  \parbox{\columnwidth}{\scriptsize $^{\mathrm{N}}$NeuJeans~\cite{neujeans}; time is taken from its paper.
}
  \vspace{-1em}
\end{table}

We evaluate the following applications, using Cerium's implementations and approximation parameters for ResNet-20, BERT-Base, and Llama3-8B~\cite{cerium}:
\begin{enumerate*}[label=(\arabic*), itemjoin={{; }}, itemjoin*={{; and }}]
  \item \textbf{HELR}, logistic regression training~\cite{HELR} for 32 iterations on MNIST with a mini-batch of 1,024 images and \result{15} bootstraps
  \item \textbf{ResNet-20}, encrypted classification of a CIFAR-10 image, with \result{20} bootstraps
  \item \textbf{ResNet-50}, encrypted classification of an ImageNet-1k image, with \result{206} bootstraps
  \item \textbf{BERT-Base}, encrypted inference on a 128-token input, with \result{997} bootstraps
  \item \textbf{Llama3-8B}, encrypted prefill on a 128-token prompt, with \result{5,890} bootstraps.
\end{enumerate*}
Both ResNets perform ReLU with a composition of three polynomials of degree 15, 15, and 27~\cite{ResnetFHE}, consuming 17 levels.

\tab{tab:sota} lists four applications in order of increasing complexity. On the B300, \sys{} runs HELR, ResNet-20, ResNet-50, and BERT-Base \derived{1.8--2.2$\times$} faster than Cerium's backend, close to the bootstrap's \derived{2.0$\times$}. Similarly, Ch.+\sysFirst{} is \derived{1.5--1.6$\times$}\modifiedon{2026-11-12} faster than Cheddar. \sys{}'s advantage relative to Theodosian grows on the compute-bound HBM GPUs, and it is \derived{$2.0\times$}\modifiedon{2026-11-13} faster on the B200. \sys{} runs ResNet-50 on the A100 in \result{9.99\,s}\modifiedon{2026-11-13}, \derived{$5.6\times$} faster than NeuJeans~\cite{neujeans}. On the B300, \sys{} classifies one image in under \result{3\,s}.

\begin{table}[t]%
  \caption{Multi-GPU Scaling of Applications Using \sys{}}%
  \vspace{-0.75em}
  \label{tab:mgpu}%
  \addedon{2026-11-10}%
  \centering
  {\Small\begin{tabular*}{\columnwidth}{@{\extracolsep{\fill}}llrrrr@{}}
\toprule
GPU & Application & 1$\times$ & 2$\times$ & 4$\times$ & 8$\times$ \\
\midrule
\multirow{5}{*}{A100 SXM} & Bootstrap (ms) & 24.1 & 16.5 & 12.3 & 11.3 \\
 & ResNet-20 (ms) & 804 & 589 & 494 & 467 \\
 & ResNet-50 (s) & 9.99 & 5.39 & 3.13 & 2.51 \\
 & BERT-Base (s) & 46.9 & 29.9 & 19.2 & 14.7 \\
 & Llama3-8B Prefill (s) & 479 & 247 & 129 & 77.8 \\
\midrule
\multirow{5}{*}{H200 SXM} & Bootstrap (ms) & 10.3 & 7.22 & 5.72 & 4.96 \\
 & ResNet-20 (ms) & 353 & 268 & 232 & 211 \\
 & ResNet-50 (s) & 4.50 & 2.79 & 1.68 & 1.19 \\
 & BERT-Base (s) & 21.2 & 13.3 & 8.56 & 6.62 \\
 & Llama3-8B Prefill (s) & 234 & 121 & 64.7 & 39.0 \\
\midrule
\multirow{5}{*}{B200 SXM} & Bootstrap (ms) & 7.01 & 5.21 & 4.41 & 3.92 \\
 & ResNet-20 (ms) & 240 & 198 & 177 & 164 \\
 & ResNet-50 (s) & 3.04 & 2.02 & 1.25 & 0.917 \\
 & BERT-Base (s) & 14.8 & 9.11 & 5.99 & 4.66 \\
 & Llama3-8B Prefill (s) & 145 & 75.0 & 40.0 & 22.4 \\
\midrule
\multirow{5}{*}{B300 SXM} & Bootstrap (ms) & 6.55 & 5.05 & 4.26 & 3.79 \\
 & ResNet-20 (ms) & 233 & 191 & 170 & 158 \\
 & ResNet-50 (s) & 2.89 & 1.95 & 1.22 & 0.887 \\
 & BERT-Base (s) & 13.8 & 8.67 & 5.59 & 4.46 \\
 & Llama3-8B Prefill (s) & 140 & 72.7 & 38.6 & 21.9 \\
\midrule
\multirow{5}{*}{VR200} & Bootstrap (ms) & \peachresult{4.37} & \peachresult{3.91} & \peachresult{3.46} & --\rlap{$^{*}$} \\
 & ResNet-20 (ms) & \peachresult{161} & \peachresult{145} & \peachresult{135} & --\rlap{$^{*}$} \\
 & ResNet-50 (s) & \peachresult{1.99} & \peachresult{1.34} & \peachresult{0.835} & --\rlap{$^{*}$} \\
 & BERT-Base (s) & \peachresult{9.13} & \peachresult{5.78} & \peachresult{3.73} & --\rlap{$^{*}$} \\
 & Llama3-8B Prefill (s) & \peachresult{94.6} & \peachresult{54.9} & \peachresult{24.2} & --\rlap{$^{*}$} \\
\bottomrule
\end{tabular*}
\par}
  \vspace{1pt}
  \parbox{\columnwidth}{\scriptsize \mnew{$^{*}$Run on an NVIDIA Vera Rubin NVL4 node, which holds four GPUs.}}
  \vspace{-2em}
\end{table}

\tab{tab:mgpu} shows the multi-GPU scaling behavior of \sys{} using 1--8 GPUs. Larger programs scale better. Eight GPUs speed up the bootstrap and ResNet-20 by \derived{1.5--2.1$\times$}, ResNet-50 and BERT-Base by \derived{3.1--4.0$\times$}\modifiedon{2026-11-14}, and Llama3-8B by \derived{6.0--6.5$\times$}\modifiedon{2026-11-14}. On eight B300s, \sys{} runs the bootstrap, ResNet-20, BERT-Base, and Llama3-8B in about half the time Cerium reports on eight B200s~\cite{cerium}. Four VR200s are faster than eight B300s on every program except Llama3-8B.

\section{Related Work}\label{sec:related}

Prior Tensor Core FHE approaches primarily aim to improve the NTT using one number format.
TensorFHE~\cite{TensorFHE} and WarpDrive~\cite{WarpDrive} split each 32-bit residue into bytes for INT8. Neo~\cite{Neo} and HyperDrive~\cite{HyperDrive} slice residues for FP64, and Neo also maps base conversion and the key-switching inner product to Tensor Cores. 
This paper shows that neither INT8 nor FP64 works well across all GPUs; FP16-based emulation and specialization are needed.
\sys{} bootstraps in \result{25.1}\modifiedon{2026-11-14}/\result{13.2}\,ms on the A100 PCIe/H100 GPUs\footnote{The A100 80GB PCIe GPU is the same board that HyperDrive measures.}, \derived{1.3$\times$}/\derived{1.9$\times$} faster than HyperDrive’s fastest published times of 33.5/24.7\,ms.
WarpDrive, Neo, and TensorFHE are slower still, at 121--250\,ms per ciphertext on the A100.
GME~\cite{GME} and FHECore~\cite{ai_daksha2026fhecore} propose hardware extensions for FHE on GPUs. \sys{} can aid these works to identify the limits of GPUs. 
Orion~\cite{Orion} and Rotom~\cite{Rotom} build FHE circuit compilers that can benefit from \sys{}'s backend.

\section{Discussion}\label{sec:discussion}

\begin{figure}[ht]%
  \centering
  \modifiedon{2026-11-12}%
  \includegraphics{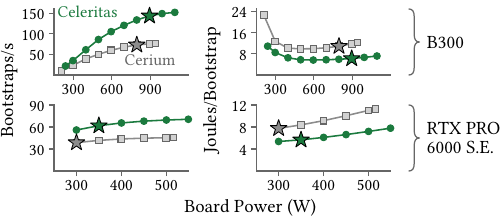}
  \vspace{-2.1em}
  \caption{Bootstrap throughput and energy against board power. Each point is one power limit. Stars mark the least energy-delay product. Energy includes idle power.}
  \label{fig:power}
  \vspace{-0em}%
\end{figure}

\textbf{Energy Efficiency.}
Datacenter GPU power limits are provisioned for AI workloads. FHE, however, achieves better energy efficiency below these default limits (\fig{fig:power}). At the B300's default
1,100\,W limit, \sys{} consumes \result{7.2\,J} per
bootstrap, \derived{42\%} less than Cerium.
Reducing the limit to 900\,W minimizes the energy-delay
product, saving \derived{13\%} energy at a
\derived{6\%} throughput cost. Energy is
lowest at 600\,W (\result{5.7\,J}). Further reductions
lengthen execution, such that a lower power limit increases the energy per bootstrap. 
The RTX PRO 6000 S.E. is limited to 600\,W, but at that point it consumes \result{7.8\,J} per bootstrap at less than half the B300's maximum throughput. 
At their minimum
energy-delay points, the RTX PRO 6000 consumes
\result{5.7\,J} at 350\,W, compared with the B300's
\result{6.2\,J} at 900\,W. At all points, \sys{} uses
\derived{>30\%} less energy than Cerium.

\textbf{NTT on Tensor Cores.}
Unlike prior approaches that use Tensor Cores for NTT~\cite{TensorFHE, Neo, WarpDrive, HyperDrive},
\sys{} uses them only for base conversion. To evaluate this choice, we implemented FP16 Tensor Core transforms.
On the B300, these issue \result{29--44\%}\modifiedon{2026-11-14} more instructions per coefficient than \sys{}'s vector-core kernels, slowing both the transforms and the end-to-end bootstrap.
Although Tensor Cores absorb multiplications and additions within a butterfly block, modular reduction remains on the vector cores.
In this mapping, each stage therefore requires reconstructing its results from FP16 digit planes and reducing them before proceeding.
Moreover, the NTT lies near the B300's roofline ridge point, with memory and instruction execution-time floors within about \derived{3\%} of each other. 
Thus, even eliminating multiplication entirely would leave the memory floor and little room for improvement. WarpDrive likewise reports only a 4--10\% speedup for its Tensor Core NTT over its vector-core implementation.
\sys{} therefore retains vector-core transforms and reserves Tensor Cores for base conversion, whose arithmetic-intensive matrix structure offers greater opportunity to amortize emulation overheads.
\section{Conclusion}
\label{sec:conclusion}

This paper presents \sys{}, an architecture-aware kernel specialization framework for CKKS-FHE. \sys{} shows that CKKS's broad implementation space can be exploited using architecture-aware analysis to generate specialized kernels that tailor execution to each GPU's resource balance and fused workload structure. 
It combines address amortization, range-tracked modular arithmetic, Compressed Shoup, and exact FP16 Tensor Core base conversion with architecture- and shape-specific kernel variants. Together, these techniques deliver
$1.3$--$2.1\times$ speedups over Cerium across various GPUs, completing CKKS bootstrapping in under $7\,\mathrm{ms}$ on B300 and under $5\,\mathrm{ms}$ on VR200.
These results demonstrate how GPU programmability, architecture-aware specialization, and compiler support can together unlock substantial end-to-end speedups.

\bibliographystyle{ACM-Reference-Format}
\bibliography{bib/fhe,bib/cerium,bib/gen}

\end{document}